\documentclass[conference,10pt]{IEEEtran}
\usepackage{cite}
\usepackage{amsmath}
\usepackage{graphicx}
\usepackage{booktabs}
\usepackage{multirow}
\usepackage{array}
\usepackage{stfloats}
\newcolumntype{L}[1]{>{\raggedright\arraybackslash}p{#1}}
\usepackage[hidelinks]{hyperref}
\graphicspath{{figs/}}
\newcommand{\DA}{Structera~A}

\begin{document}

\title{RaBitQ Vector Search on the Arm Cores of a CXL Memory Device: Costs, Energy, and a Hot Tier}
\author{\IEEEauthorblockN{Shiju Li, Younghoon Min, Hoshik Kim, Jongryool Kim}\IEEEauthorblockA{SK hynix America\\
San Jose, CA, USA\\ \{shiju.li, younghoon.min, hoshik.kim, jongryool.kim\}@sk.com}}
\maketitle

\begin{figure*}[t]
\centering
\includegraphics[width=\textwidth]{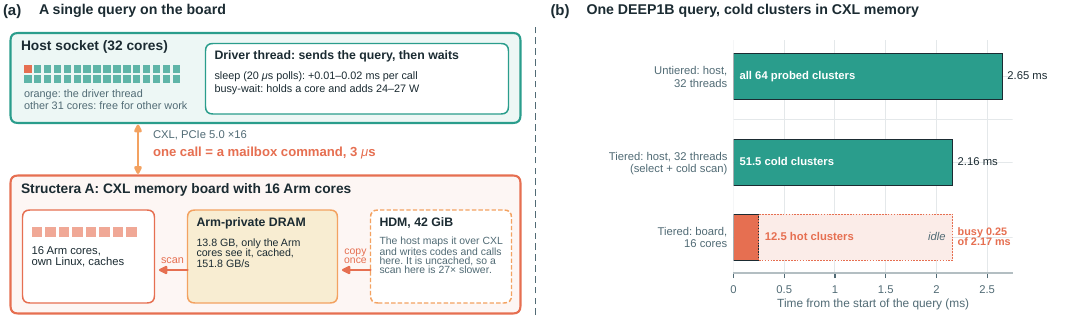}
\caption{The two uses of \DA{} in this paper. (a)~A single query on the board: the host sends one call through a
mailbox in the HDM, and the 16 Arm cores scan codes that were copied once to their private DRAM. (b)~One DEEP1B query with
the hot tier, cold clusters in CXL memory (\S\ref{sec:tier}): the board scans 12.5 of the 64 probed clusters on average
and the host scans the rest. The board finishes in about a tenth of the query time (schematic of median times).}
\label{fig:hw}
\end{figure*}

\begin{figure*}[t]
\centering
\includegraphics[width=\textwidth]{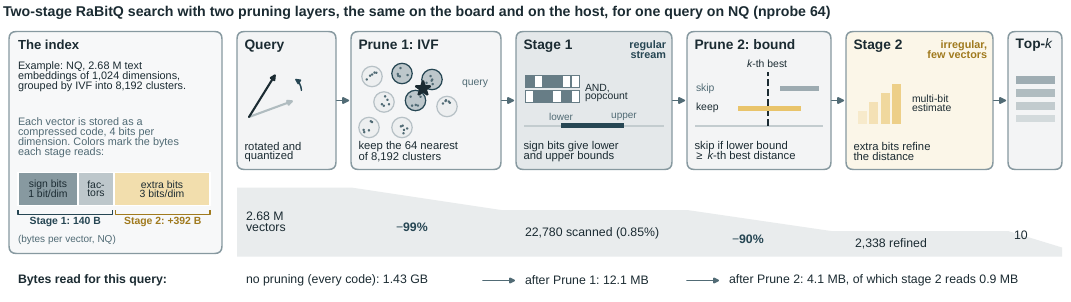}
\caption{Two-stage RaBitQ search on an IVF index and the vectors left after each step for one NQ query at nprobe 64
(funnel not to scale).}
\label{fig:search}
\end{figure*}

\begin{abstract}
Some CXL memory devices carry processors. We measure two-stage RaBitQ vector search on one, Marvell's Structera~A with
16 Arm cores. Its speed depends on four costs: the call, the memory path, the waiting host thread, and irregular
refinement. With these handled, one board reaches the single-query IVF latency of a tuned 32-core host socket at about a
third of the incremental energy. On billion-scale DEEP1B, the board keeps the most-probed clusters as a hot tier in
front of CXL memory, which lowers median latency by 18\% and energy by 17\%. Against a host DRAM cache with the same
clusters, it saves 13\% energy at equal latency. The gain grows with the memory its cores reach.
\end{abstract}

\section{Introduction}\label{sec:intro}
Retrieval-augmented generation searches large embedding indexes for every request. The indexes often exceed GPU memory. Host DRAM could hold them, but it serves the main workload, and each socket's memory channels cap its capacity, so the indexes are moving into CXL memory, which adds capacity behind a PCIe link. Some CXL memory devices also place processors next to that
memory: the search can then run where the vectors are stored, only the query and the result cross the link, and the
host's cores stay with the main workload. Prior work proposes specialized near-memory ANN hardware, mostly
evaluated in simulation~\cite{spanns,drex,karat,ansmet,cxlanns,cosmos,tieranns}, runs ANN search on DRAM
processing-in-memory~\cite{prismann,drimann,upanns}, or characterizes real near-memory and CXL hardware without device-side search~\cite{prim,demystifycxl,hbmpim,aim,cxlpnm}. CANNON~\cite{cannon} implements an ANN design on real
CXL hardware. We instead measure an existing general-purpose CXL near-memory processor on quantized IVF search, from
single queries to a billion-vector index. Simulators rarely model the path to the work: the call, the runtime, and the
waiting thread.

We ask: \emph{what makes a CXL near-memory processor fast for quantized vector search, and how does it serve an index
larger than the memory its cores can reach?} We study Marvell's \DA{}~\cite{structera}, a CXL memory board whose 16 Arm cores run their
own Linux and take a call in microseconds. It runs two-stage RaBitQ search~\cite{rabitq,extrabitq} on
FAISS~\cite{faiss} codes, on six datasets of 96 to 3,072 dimensions, and runs IVF end to end. We compare it with a
thread-tuned host that reads its local DRAM, the strongest host case: reading the same codes over CXL is
4--21\% slower on DEEP10M and NQ. We compute every IVF call once and check recall against FAISS.

Targeted experiments separate invocation, memory-path, and host-runtime costs from scan computation. The natural
expectation is that being near the data, with high internal bandwidth, makes the search fast. On the same board and
the same codes, however, the scan is 27$\times$ slower when the cores read the codes in place than after one copy to
cacheable memory, and on 1,024-dimensional IVF queries the refinement of a few vectors takes about half of the device
time. Bandwidth alone does not decide speed, but the costs around the scan do. If bandwidth decided, a device should
maximize internal bandwidth and cores. Because the costs around the scan decide, it should instead compute on
cacheable memory, keep each call cheap, and handle irregular refinement well. In near-memory vector search,
\emph{the work is cheap, but reaching it is expensive}. For a billion-vector index, we use the board as a hot tier
that searches the most-probed clusters in place (Fig.~\ref{fig:hw}b).

In this work, we make four contributions:
\begin{itemize}
\item \textbf{Four costs on a real device.} We isolate each cost around the scan on \DA{} with its own experiment: an
empty call costs 3~$\mu$s, the memory path changes the scan rate by 27$\times$, a busy-waiting host thread occupies a
host core and adds 24--27~W, and refinement takes 53--61\% of device time on 1,024-dimensional IVF queries.
Table~\ref{tab:rules} turns them into design rules.
\item \textbf{A measured-work latency model.} Given the bytes a query reads in each stage, a model with three fitted
costs predicts held-out cases with a 2.9\% median error and attributes a query's time to the call, the scan, and
refinement.
\item \textbf{An end-to-end comparison with a tuned host.} One 16-core board matches a thread-tuned 32-core host
socket on single-query IVF latency, and a sleeping driver thread adds only 0.01--0.02~ms. At that latency it uses
about one third of the incremental energy per query (DEEP10M and NQ, nprobe 64). It lies on the measured energy--latency
Pareto front and matches the throughput of about 4--7 host cores.
\item \textbf{A hot tier at billion scale.} On DEEP1B (76 decimal GB of codes, IDs excluded), the board holds the
most-probed 12~GB of clusters while the host scans the rest from CXL memory. Against the same index without the board,
the median latency falls by 18\%, the p99 by 29\%, and the energy per query by 17\%. Against a host that uses the same 12~GB of DRAM as a
cache, the latency is the same and the energy per query is 13\% lower.
\end{itemize}

\section{Background and Experimental Setup}\label{sec:background}
\subsection{Two-Stage RaBitQ Search}
The index has two layers (Fig.~\ref{fig:search}). An IVF index groups the vectors
into clusters, and a query scans only the \emph{nprobe} clusters nearest to it, 0.1--3.4\% of the data here, while a flat search scans all vectors. We study these scan-based searches. Graph search, which is limited by dependent random accesses, is outside this study. Each vector is stored as a RaBitQ code~\cite{rabitq,extrabitq}: RaBitQ subtracts a center,
normalizes the vector, applies a random rotation, and keeps one sign bit and three extra bits per dimension plus a few
factors. The query is rotated and quantized to a few bits per dimension, and the search runs in two stages. Stage~1
touches every scanned vector: AND and popcount over the sign bits give a lower and an upper bound on its distance,
from 28~bytes per vector at 96 dimensions and 140~bytes at 1,024. A vector whose lower bound is at least the current
$k$-th distance is skipped. Stage~2 reads the extra bits of the survivors only (44 or 392~bytes) and computes the
multi-bit estimate. Stage~1 is thus a regular stream and stage~2 irregular work on few vectors (Fig.~\ref{fig:search},
bottom). Pruning matters in memory as on disk: for one NQ query it cuts the bytes read from 1.43~GB to 4.1~MB.

Among quantization methods, product quantization~\cite{pq} estimates a distance by summing table entries, whereas RaBitQ~\cite{rabitq} quantizes each dimension to one bit with an error bound, and extended
RaBitQ~\cite{extrabitq} adds bits per dimension. The bound enables the two stages we study: a popcount scan prunes
most vectors before stage~2, which suits simple cores.

The skip test is safe only if the lower bound holds. FAISS leaves out the query's quantization error, which the
RaBitQ paper bounds only for randomized rounding~\cite{rabitq}, whereas FAISS rounds deterministically. We compare
with the same search on unquantized queries (FAISS 1.15.1, 1,000 queries, nprobe 16/64/256). FAISS computes the final
distance with the unquantized query, so only the skip test differs. With the 4-bit queries used here, 6/3/3 DEEP10M
and 3/2/2 NQ queries lose a top-10 neighbor, but with 2-bit queries 83/84/88 and 36/29/28 do, so lowering the query
bits to save stage-1 work needs a bound that includes the query error.

\subsection{Hardware Platform}
\DA{} is a CXL memory board (the 2504 reference board) whose 16 Arm Neoverse~V2 cores run their own Linux
(Fig.~\ref{fig:hw}a). The host maps 42~GiB of the board's DRAM over CXL as host-managed device memory (HDM) and writes
the codes there. The device copies them once into its 13.8~GB of Arm-private DRAM, which its cores read through their
caches, and takes each call through a software mailbox that we place in the HDM. One host thread drives the
board: it sends the query and waits for the result. For the billion-scale tier (\S\ref{sec:tier}), the server also
holds a second CXL card used as plain CXL memory: the host maps its 233~GB of DDR5 as HDM and reads the cold
codes from it. Both cards were purchased.

The host baseline runs on Server~1, and \DA{} is in Server~2 for the latency runs. Both servers have two Xeon 6730P
CPUs (32 cores per socket, SMT~2) and run transparent huge pages in madvise mode. The host baseline runs on 4~KB pages, and backing its codes with transparent huge pages changes its IVF latency at nprobe 64 by at most 1.4\% (5 runs each).
 Server~1 populates 4 of 8 DDR5
channels per socket. Server~2's host is slower, so this choice is conservative for \DA{}. For the energy runs (\S\ref{sec:energy}), \DA{} was later moved to Server~1, where its median sleep-wait IVF latency is unchanged (0.200 and 0.464~ms on DEEP10M and NQ at nprobe 64,
as in Server~2). The energy runs and all of \S\ref{sec:tier} use Server~1, with both cards on socket~0. Host code uses
gcc 13.3 (\texttt{-O3 -march=native}, OpenMP).

\subsection{Evaluation Methodology}\label{sec:method}
\textbf{Workloads.} DEEP100M and DEEP10M ($d=96$)~\cite{deep1b,bigann21}, GIST1M ($d=960$)~\cite{pq},
OpenAI-3072 (0.999M)~\cite{qdrantdbpedia}, and the BEIR~\cite{beir} corpora NQ (2.68M) and HotpotQA (5.23M) with
1,024-dimensional embeddings~\cite{cohereembed}. Each has 200 queries, with $k=10$ and 4-bit codes. IVF indexes are built by
FAISS \texttt{IndexIVFRaBitQ} (16,384 clusters for DEEP10M, 8,192 for NQ and HotpotQA), and \DA{} and the host use
its codes unchanged. Recall@10 is that of FAISS with these codes (0.65--0.92, Table~\ref{tab:ivf}),
without reranking. \S\ref{sec:tier} uses DEEP1B ($10^9$ vectors, $d=96$)~\cite{deep1b} with 65,536 clusters,
4-bit codes (76~GB), and 10,000 queries, half for evaluation and half to choose the hot clusters.

\textbf{Protocol.} Latency is end to end on the host clock, from submission to the merged top-$k$, so host timing
includes the final merge, as the time \DA{}'s host sees does. Queries run one at a time unless stated. For IVF and the
end-to-end comparison, every call computes once: 200 queries are cycled 50 times, giving 10,000 recorded calls per
configuration after 200 warm-up calls (2,000 calls for the host on one thread), one query at a time. For each run, we take the median,
p95, and p99 over its 10,000 calls and report the median over runs of each statistic: 5 runs on \DA{}, which agree
within 1\%, and 6 runs on the host in two sessions, which agree within 2\% at 32 threads and within 4\% at 16 threads. Full flat scans
compute each query once, 5 runs. In the scan-length sweeps, \DA{} computes each call once, and per-vector costs come
from best-of-3 sweeps.
The host is tuned by a thread sweep (1 to 64): 32 threads, one per physical core of one socket and pinned, are the
fastest in every case, while 64 threads with SMT are 11--36\% slower. Incremental energy per query is the time integral of
whole-server BMC power (1~Hz) above idle, divided by the number of completed queries (IVF: 3 runs of 20--56~s with 16--47 readings; full scans:
3 runs of 40--66~s with 34--56 readings). All energy runs use Server~1
with the host and both cards installed together. Idle power is measured with no search program
running on the host or the cards, so the board's increment includes the power its program uses while waiting for
queries (18.9~W for \DA{}'s Arm program). Time per query in an energy run is its duration over completed queries and
includes the gap between calls (on NQ, 0.483~ms for \DA{} against a 0.464~ms median call latency).

\textbf{Correctness.} \DA{} and the host run the same one-pass search (top-$k$ heap per thread), and it
returns the same top-10 ids as the host. IVF recall@10 is within 0.0015 of FAISS.

\section{Performance Characterization}\label{sec:factors}
Four factors matter (Table~\ref{tab:rules}): two around the call, its fixed cost and how the host waits for it; the
memory path the device reads; and the work itself, streaming and refinement.

\subsection{Invocation and Host Runtime Overhead}
A call to \DA{} costs microseconds. We scan only the first $n$ vectors of a dataset in one call: the empty call takes
2.9--3.5~$\mu$s, and a call that scans 1,000 vectors takes 0.016~ms on DEEP and 0.08~ms on 1,024-dimensional data.
A call must cost little next to one query's work, which is 0.18--0.61~ms on \DA{} for IVF at nprobe 64
(Table~\ref{tab:ivf}). A fixed cost of 1~ms per call would make these queries 2.6--6.4$\times$ slower.

The host side of a call costs host CPU time and power, and its sleeps must be precise. While the device searches, a host thread waits. On \DA{}, a busy-waiting
thread uses as much host CPU as the query takes (34.5~ms per DEEP100M query, Server~2) and adds 24--27~W of server
power (3 runs in Server~1, \S\ref{sec:energy}), whereas sleep-waiting with 20~$\mu$s between polls cuts the host CPU to
4.3~ms without changing the latency (Server~2, one run each).
The sleeps must be precise: with Linux's default timer slack of 50~$\mu$s, a 20~$\mu$s sleep can last up to about
70~$\mu$s. Setting the slack to 1~$\mu$s cut the time per DEEP10M IVF query from 0.177 to 0.143~ms in an otherwise
identical run.
Then sleep-waiting adds only
0.01--0.02~ms to an IVF call (DEEP10M 0.200 against 0.184~ms, NQ 0.464 against 0.452~ms at nprobe 64).

\emph{Lesson: the host side is part of the device's latency and cost, so the waiting thread needs
short, precise sleeps.}

\subsection{Device Memory Access Paths}\label{sec:path}
\begin{figure}[t]
\centering
\includegraphics[width=\columnwidth]{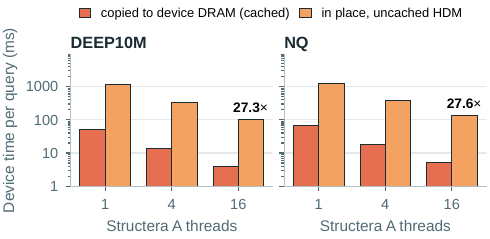}
\caption{The memory path on \DA{}: time per query for codes copied to private DRAM and for codes scanned in place in the uncached HDM (5 runs). The same scan is 27$\times$ slower in place.}
\label{fig:cache}
\end{figure}

Where the codes sit on the device decides the scan rate. We scan the same codes in place in \DA{}'s uncached HDM and after copying them once to its cacheable Arm-private DRAM (Fig.~\ref{fig:cache}). In place, the scan is
27$\times$ slower on 16 cores (DEEP10M 104.8 against 3.84~ms; NQ 139.2 against 5.05~ms) and scales less efficiently:
11.4$\times$ and 8.9$\times$ from 1 to 16 threads, against 13.2$\times$ and 13.8$\times$. A sequential read reaches
12.4~GB/s from the HDM and 151.8~GB/s from private DRAM, but the scan reaches only 2.7~GB/s in place, because it
issues many small loads to several arrays per vector. The copy costs about two in-place queries (0.29~s for NQ's
1.4~GB). The experiment changes both the cache attribute and the access path, so we do not attribute the factor to
caching alone. This memory also sets the size of the fast resident index, about 13~GB of codes in the tested reference-board
configuration (DEEP100M fits, DEEP1B does not). A larger index is split into tiers, and \S\ref{sec:tier} measures
the board as a hot tier.

\emph{Lesson: device-visible capacity helps only when the access path serves the scan's fine-grained loads well. On \DA{}, one copy to cacheable memory makes the search 27$\times$ faster.}

\subsection{Streaming and Refinement Costs}
\begin{figure}[t]
\centering
\includegraphics[width=\columnwidth]{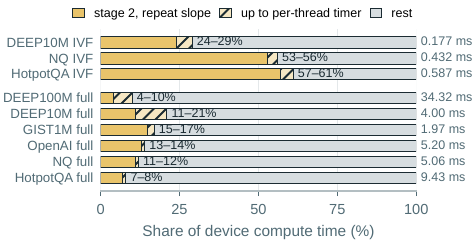}
\caption{\DA{}: share of stage~2 (refinement) in device compute time, IVF at nprobe 64 and full scans, by
two estimates (3 runs each): the slope over $R$ repeats (solid; a lower bound on 96-d) and a per-thread timer
around each first-pass stage-2 call (hatched to its value). Right: device time per query.}
\label{fig:stage2}
\end{figure}

Once the call is cheap, refinement takes much of the device time on high-dimensional data. We estimate the stage-2 cost on \DA{} by
controlled repetition: each refined vector's stage-2 work is repeated $R$ = 1, 2, 3 times with the same result, and
the slope of device time over $R$ estimates the stage-2 time (Fig.~\ref{fig:stage2}). A second estimate sums a per-thread timer around each
first-pass stage-2 call on the slowest thread, after subtracting the timer's calibrated cost. On 1,024-dimensional data the two agree within 6--19\%, but on 96-dimensional data the repeats
find their data in cache, so the slope is a lower bound. The two estimates indicate that refinement takes roughly half of the device
time on 1,024-dimensional IVF queries (53--61\%), 24--29\% on 96-dimensional ones, and 4--21\% on full scans. The cost per refined vector is nearly constant across
scan lengths: by the repeat slope, a median of 7~ns (96-d) and 88--95~ns (1,024-d) of wall time on 16 threads, while the
per-thread timer puts the first pass on 96-d data at 16--18~ns. Stage~1 costs about 0.012~ns per byte of
codes on both dimensions, about 85~GB/s of codes, and a long scan costs 1.63--1.68~ns per 1,024-dimensional vector.

\emph{Lesson: refinement decides short, high-dimensional searches, so a device for indexed search needs cores that
handle this irregular work well, not only fast streaming.}

\begin{table}[t]
\caption{Design rules from the measured factors.}
\label{tab:rules}
\footnotesize
\setlength{\tabcolsep}{2.5pt}
\begin{tabular}{@{}L{0.19\columnwidth}L{0.50\columnwidth}L{0.27\columnwidth}@{}}
\toprule
Factor & Measured effect & When it matters \\
\midrule
Call cost & 3~$\mu$s empty call, 0.016~ms per 1,000 vectors & IVF-sized scans \\
Memory path & 27$\times$ slower in place in HDM & fine-grained loads \\
Host waiting & busy-wait: 1 host core, +24--27~W & every call \\
Refinement & 53--61\% of device time & 1,024-d IVF \\
Streaming & 1.63--1.68~ns per 1,024-d vector, about 85~GB/s of codes & full scans \\
Capacity & about 13~GB of codes in cached DRAM (tested reference-board configuration) & resident index, or a hot
tier beyond it (\S\ref{sec:tier}) \\
\bottomrule
\end{tabular}
\end{table}

\section{Latency Modeling}\label{sec:model}
\begin{figure}[t]
\centering
\includegraphics[width=\columnwidth]{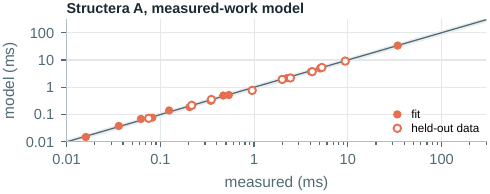}
\caption{Measured-work model against measurement (log--log, shaded: $\pm$20\%): fit on DEEP100M and NQ, held out
HotpotQA and three full scans.}
\label{fig:model}
\end{figure}

We model the latency from a query's measured work:
\begin{equation}
t = F + c_1\, n\, b_1 + c_2\, N_{\text{ref}}\, b_2,
\end{equation}
where the work is measured: $n$ vectors scanned and $N_{\text{ref}}$ refined, with $b_1$ and $b_2$ stage-1 and
stage-2 bytes per vector; the costs $F$, $c_1$, and $c_2$ are fitted. Fitted on the DEEP100M and NQ sweeps (single calls, refine counts measured at
every length), $F=0.0065$~ms, $c_1=0.0113$~ns/B, and $c_2=0.262$~ns/B (wall time on 16 threads). The median (maximum)
error is 6.3\% (13.7\%) on the 13 fitted points and 2.9\% (19.6\%) on 9 held-out points: the HotpotQA sweep and the
full scans of OpenAI-3072, GIST1M, and DEEP10M (Fig.~\ref{fig:model}; DEEP10M shares its vectors with the fitted
10M prefix of DEEP100M, and without it the median is unchanged). On the same data, a fixed-plus-linear model without
the refinement term misses by 28.9\% on fitted and 22.7\% on held-out points, so the refinement term is needed. The
refine count measured on \DA{} grows as $n^{0.47}$ on DEEP but $n^{0.27}$--$n^{0.29}$ on NQ and HotpotQA, so the model
takes it as measured input.

\begin{table}[t]
\caption{IVF search, one computation per call (10,000 calls): latency in ms, median and p99. \DA{} busy-waits (5 runs), and the host has 6 runs in two sessions. Recall@10 is \DA{}'s.}
\label{tab:ivf}
\scriptsize
\setlength{\tabcolsep}{2.6pt}
\begin{tabular}{@{}llcrrrrr@{}}
\toprule
 & & & \multicolumn{1}{c}{\DA{}} & \multicolumn{1}{c}{Host 32} & Host 16 & Host 64 & Host 1 \\
 & np. & Rec. & med (p99) & med (p99) & med & med & med \\
\midrule
\multirow{3}{*}{DEEP10M} & 16 & 0.778 & 0.132 (0.21) & 0.163 (0.32) & 0.205 & 0.187 & 0.511 \\
 & 64 & 0.873 & 0.184 (0.27) & 0.210 (0.38) & 0.282 & 0.236 & 0.896 \\
 & 256 & 0.897 & 0.298 (0.43) & 0.312 (0.46) & 0.471 & 0.345 & 2.226 \\
\midrule
\multirow{3}{*}{NQ} & 16 & 0.761 & 0.300 (0.37) & 0.270 (0.39) & 0.440 & 0.334 & 1.625 \\
 & 64 & 0.865 & 0.452 (0.57) & 0.430 (0.57) & 0.693 & 0.552 & 2.188 \\
 & 256 & 0.921 & 0.748 (0.93) & 0.724 (0.94) & 1.048 & 0.977 & 4.074 \\
\midrule
\multirow{3}{*}{HotpotQA} & 16 & 0.647 & 0.380 (0.48) & 0.357 (0.48) & 0.576 & 0.451 & 1.927 \\
 & 64 & 0.787 & 0.610 (0.81) & 0.588 (0.84) & 0.935 & 0.767 & 2.838 \\
 & 256 & 0.884 & 1.079 (1.32) & 1.017 (1.47) & 1.470 & 1.378 & 6.094 \\
\bottomrule
\end{tabular}
\end{table}

\section{End-to-End Evaluation}\label{sec:e2e}
\begin{figure*}[t]
\centering
\includegraphics[width=\textwidth]{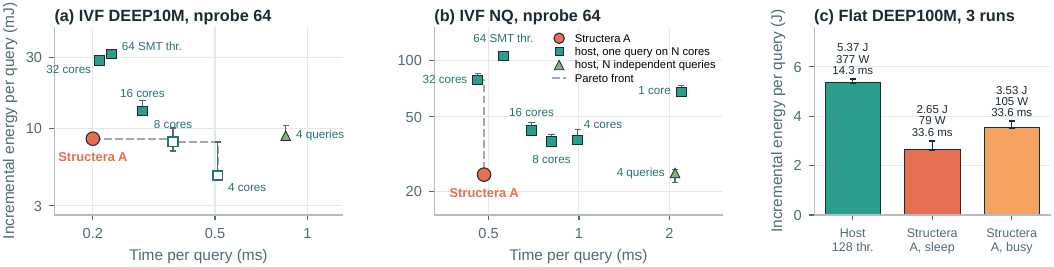}
\caption{Incremental energy per query. (a,~b)~IVF at nprobe 64 against
time per query: median of 3 runs with min--max bars. \DA{} sleep-waits (0.200 and 0.483~ms per query, against 0.184 and 0.452~ms
busy-waiting in Table~\ref{tab:ivf}). The host runs one query on $N$ pinned cores
(squares; hollow: power increment within the meter's noise) or $N$ independent queries (triangles, at their median latency). Dashed line: Pareto front. (c)~Flat DEEP100M, median of 3 runs with min--max bars: energy, power, and time per
query in the run.}
\label{fig:energy}
\end{figure*}
\subsection{Latency and Throughput}
\begin{figure}[t]
\centering
\includegraphics[width=\columnwidth]{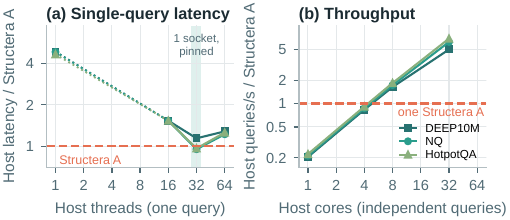}
\caption{The host against one \DA{} at nprobe 64 (measured ratios). (a)~Median single-query latency of the
host on 1--64 threads over \DA{}'s. (b)~Queries per second of the host running independent
queries, one per core, over one \DA{} serving one query at a time. Dotted: not measured.}
\label{fig:hostsweep}
\end{figure}

\textbf{Single-query latency.} \DA{} runs IVF end to end on its 16 cores: centroid distances, cluster selection,
per-cluster query quantization as in FAISS, and the scans. The host runs the same algorithm and code with AVX-512. Table~\ref{tab:ivf} gives the results with
one computation per call. One board matches the tuned host socket (32 cores) on single-query latency: the host-to-device median latency
ratio is 1.05--1.23 on DEEP10M, \DA{} is 3--11\% slower on the 1,024-dimensional datasets, and at p99 it is equal or
better in every case (host 1.00--1.51$\times$ \DA{}'s). Against half a socket (16 cores) \DA{} is 1.36--1.58$\times$ faster at the
median, and against one core 3.9--7.5$\times$. The host needs a whole
socket to match one board (Fig.~\ref{fig:hostsweep}a): its latency falls up to 32 threads, one per physical core,
and rises again with 64 SMT threads.

\textbf{Throughput.} \DA{} serves 1,602--5,400 queries per second at nprobe 64, one query at a time. A host
needs 3.8--7.4 cores, each on its own queries, to match this rate (nprobe 16--256,
Fig.~\ref{fig:hostsweep}b), and a full socket running 32 independent queries serves 5.0--6.8$\times$ more at nprobe 64. At about the board's rate (4 cores), however, the host's median latency
is 4.4--4.7$\times$ \DA{}'s and its p99 4.4--5.4$\times$ as high. The board thus suits
latency-sensitive serving next to a busy host.

\subsection{Energy and Host Resource Usage}\label{sec:energy}
\textbf{Energy at comparable latency.} Fig.~\ref{fig:energy}a--b plots incremental energy against time per
query at nprobe 64. Among the measured configurations, \DA{} lies on the
energy--latency Pareto front: no host configuration is both faster and lower in energy. At comparable single-query latency the host needs its full socket and
3.2--3.4$\times$ \DA{}'s incremental energy (28.7 against 8.5~mJ on DEEP10M, 78.5 against 24.6~mJ on NQ; medians of
3 runs). With fewer cores the host reaches equal or lower energy only on DEEP10M and only at 1.8--2.6$\times$
\DA{}'s latency (4--8 cores), while on NQ, 4--16 cores still use 36--47~mJ. With 4 independent queries the host matches \DA{}'s energy at 4.3$\times$ its latency, and with 32 it uses about half of \DA{}'s energy (4.6 against 8.5~mJ on DEEP10M, 13.4 against 24.6~mJ on NQ) at 4.2--4.6$\times$ its latency. The host saves energy only by adding latency.

\textbf{Full scans and host waiting.} On full DEEP100M scans (Fig.~\ref{fig:energy}c, 3 runs each), \DA{} takes
2.3$\times$ the host's time per query and uses 1.8--2.1$\times$ less incremental energy: the host spreads each query
over 128 threads on both sockets and adds 377~W for 14.3~ms, and \DA{} 79~W for 33.6~ms (medians). Host waiting costs
energy too: with a busy-waiting thread, \DA{} adds 105 instead of 79~W, 26--35\% more energy per query. The rest of the host stays free for other work.

\section{A Hot Tier at Billion Scale}\label{sec:tier}
\DA{}'s cores reach about 13~GB of cached memory in the tested reference-board configuration (\S\ref{sec:path}),
and DEEP1B has 76~GB of codes. We therefore keep the most-probed clusters on the board and the others in host DRAM
or in CXL memory, which the host reads directly. Tiered ANN search is not new:
SPANN~\cite{spann} keeps cluster centroids in memory and posting lists on SSD, and CXL-ANNS~\cite{cxlanns} caches the
graph nodes near the entry node, which a search visits most often, in local DRAM and computes distances for the other
nodes in the CXL devices. Here the hot tier is the near-memory processor itself, which searches its clusters in place.

\begin{figure}[t]
\centering
\includegraphics[width=\columnwidth]{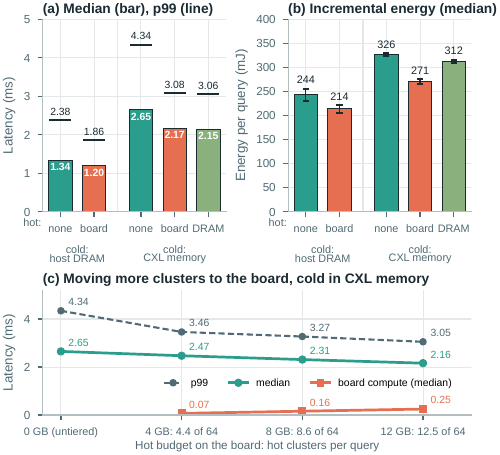}
\caption{DEEP1B at nprobe 64, 5,000 held-out queries one at a time on 32 host cores. Hot: where the 12~GB of
most-probed clusters are (none, on the board, or in a host DRAM cache). Cold: the other clusters.
(a)~Median latency (bars) and p99 (lines). (b)~Incremental energy per query. (a, b)~Two interleaved runs per
placement (bars: min and max). (c)~Latency and board compute time against the hot budget, cold in CXL memory (one
run each).}
\label{fig:tier}
\end{figure}

\textbf{Hot clusters and query flow.} We count how often the 5,000 training queries probe each cluster at nprobe 64
and fill 12~GB with the most-probed clusters. This gives 6,424 of the 65,536 clusters and 16.7\% of the vectors, and
over the 5,000 held-out queries a query finds on average 23.2\% of its scanned bytes in them. The probes are spread
out: at 12~GB the median query finds 15.8\% of its scanned bytes in hot clusters, and 9.7\% of queries probe none.
With 4, 8, 16, and 24~GB the mean share is 8.7\%, 16.3\%, 30.0\%, and 42.3\%. The host selects the 64 nearest
clusters and sends the query and the number $h$ of hot ones among them (12.5 on average) to the board. The board
selects the $h$ nearest clusters on its hot sub-index, which are exactly the hot clusters that the host selected, and
scans them while 32 host threads scan the cold clusters. The host then merges the two top-10 lists, and the tiered
search reaches the same recall@10 as the untiered search (0.843). The host threads poll the board, so all 32 cores
stay busy.

\textbf{Latency and energy.} Fig.~\ref{fig:tier} compares five placements on the 5,000 held-out queries (two runs
each, interleaved). With the cold clusters in CXL memory, the board lowers the median latency from 2.65 to 2.17~ms
(18\%), the p99 from 4.34 to 3.08~ms (29\%), and the energy per query, measured as in \S\ref{sec:energy}, from 326 to
271~mJ (17\%). In an open-loop test with the cold clusters in CXL memory (Poisson arrivals,
one pass over the queries per rate, latency from arrival), the share of queries within a 5~ms SLO rises
from 89\% to 97\%, 70\% to 91\%, and 36\% to 71\% at 100, 200, and 300 queries/s. The tier also raises the load the
search sustains: one query at a time the untiered search serves at most 367 queries/s, and at 350 queries/s its p99
reaches 68~ms, while the tiered search serves 460 queries/s and at 400 queries/s keeps its p99 at 35~ms.

\textbf{Why not host DRAM.} Keeping all 76~GB of codes in host DRAM is faster than any CXL placement (1.34~ms).
The hot tier is for the
case that motivates CXL memory, an index that host DRAM should not hold (\S\ref{sec:intro}). Even when host DRAM holds
the cold clusters, the board lowers the median latency from 1.34 to 1.20~ms (10\%), the p99 from 2.38 to 1.86~ms
(22\%), and the energy per query from 244 to 214~mJ (12\%).

\textbf{Against a host DRAM cache.} The same program can instead read the same hot clusters from 12~GB of host DRAM
rather than the board. This gives the same latency as the board (median 2.15~ms, p99 3.06~ms) and the same share
within the SLO (95\%, 91\%, and 71\%), but the board uses 13\% less energy per query in every run (271 against 312~mJ). The board
thus saves energy and 12~GB of host DRAM at equal latency.

\textbf{Headroom on the board.} At 12~GB the host's part (cluster selection and cold scan) sets the latency
(2.16~ms), while the board computes for 0.25~ms, a tenth of the query (Fig.~\ref{fig:hw}b). Moving 4, 8,
and 12~GB of clusters to the board cuts the median latency by 7\%, 13\%, and 18\% (Fig.~\ref{fig:tier}c),
while the board's time grows from 0.07 to 0.25~ms. More memory in the cores' reach would offload more of the
scan from the host.

\section{Conclusion}
On a real CXL near-memory board, the speed of quantized vector search is governed by the costs around the scan. A
16-core board reaches host-socket speed when the call costs microseconds, the cores compute on cacheable memory, the
host waits with short, precise sleeps, and the cores handle irregular refinement well. It then matches a
thread-tuned 32-core host socket on single-query IVF latency at about one third of the incremental energy and lies
on the measured energy--latency Pareto front. For an
index larger than the memory its cores reach, the board works as a hot tier. It lowers latency and energy against an
untiered index in CXL memory (18\% and 17\%), and energy at equal latency against a host DRAM cache of the same size
(13\%). The gain grows
with the memory the cores reach and with how concentrated the probes are: on DEEP1B, 16.7\% of the vectors get 23\%
of the scanned bytes. For a device designer, both parts of the study point the same way: a cheap call and more
cacheable memory within the cores' reach matter more than more internal bandwidth.

\clearpage
\bibliographystyle{IEEEtran}
\bibliography{refs}

\end{document}